# InAs Quantum Dot Scintillation Detector for Ultrafast Tracking Applications

**T. Mahajan[a], G. Biswal[a], M. Yakimov[a], V. Tokranov[a], M. Hedges[b], P. Murat[b], L. Casias[c], S.J. Addamane[c], and S. Oktyabrsky[a,*]**

[a] *University at Albany - SUNY, Albany NY 12203, USA*
[b] *Fermilab, PO Box 500, Batavia, IL 60510, USA*
[c] *Sandia National Laboratories, Albuquerque, NM 87123, US*

* Corresponding Author
E-mail address: soktyabrskyl@albany.edu

## Abstract

Advances in InAs/GaAs semiconductor quantum dot (QD) heterostructures have enabled the development of an ultrafast, high light yield scintillator with a monolithically integrated photodetector, opening new possibilities for many applications including particle tracking. The QD scintillation detector (QDSD) combines rapid optical signal generation and charge collection with intrinsically suppressed Landau noise, addressing the two fundamental factors that limit the timing performance of state-of-the-art silicon low gain avalanche detectors (LGADs). The QDSDs, where jitter noise is expected to be the dominant contributor to the time resolution, are projected to surpass that of LGADs for tracker thicknesses above approximately 40 μm. Owing to the fast optical transport, the QDSD signal shape does not change significantly with scintillator thickness. A thicker scintillator therefore produces a larger signal amplitude without adding electronic noise or the detector capacitance. Consequently, time resolution of 10 ps or better may be achievable for minimum ionizing particles in QDSDs thicker than approximately 120 μm assuming near-unity detection efficiency; at 50% efficiency, approximately twice this thickness would be required. In alpha particle measurements, a time resolution (jitter) of 10 ps was achieved with a collected charge of 10 fC and improved to approximately 4 ps at 30 fC at room temperature. The current challenges of QDSD technology are identified: the limited thickness of the epitaxial scintillation structure (20–30 μm) and the relatively low charge collection efficiency of 15%. The radiation hardness of QDSDs was evaluated using 1.5 MeV proton irradiation. With a GaAs barrier, the detector maintained its performance up to equivalent 1 Mev neutron fluence of $6×10^{13}$ $n_{eq}/cm^2$ . Both the charge collection efficiency and radiation hardness can be improved by enhancing carrier localization within the QDs, either by increasing the barrier height or by lowering the operating temperature. Using a wider-bandgap AlGaAs barrier, the QDSD demonstrated radiation tolerance up to a 1 MeV proton fluence of $6×10^{13}$ $p/cm^2$ at room temperature, corresponding to a neutron n of $5×10^{15}$ $n_{eq}/cm^2$.

# 1. Introduction

Accurate reconstruction of individual charged particle trajectories is one of the critical tasks for identifying events in high-energy physics. Modern high-luminosity (HL) experiments require precise timing information of the order of 10 picoseconds in addition to ‘xyz’ spatial tracking to correctly separate and reconstruct each track. These requirements have driven the development of 4-dimensional (4D) tracking detectors that combine spatial- and temporal-resolved sensing [1, 2].

Standard Si tracking detectors rely on carrier drift in pixelated Si diodes, typically hundreds of micrometers thick, providing excellent spatial ‘xy’ resolution down to tens of μm. Addition of a highly doped high electric field charge multiplication region to the diode allows the detector thickness to be reduced while increasing the collected charge through avalanche multiplication. Although this combination increases the charge-collection time, the resulting gain in signal amplitude improves signal-to-noise ratio and, consequently, time resolution. These devices, known as low gain avalanche detectors (LGADs), are currently considered leading candidates for 4D tracking applications.

The target timing requirements for 4D tracking were estimated at 10-30 ps in current HL-LHC experiments [2-4], with potentially more stringent requirements in the future. The performance of different types of tracking detectors was analyzed, leading to several design rules for maximizing the signal slew rate: minimizing detector thickness, increasing the electric field, reducing the active volume and minimizing capacitance. The first two requirements, however, inevitably reduce the signal-to-noise ratio limiting the minimum thickness of Si detectors. Nevertheless, impressive time resolution for minimum ionizing particles has been reported, including 35 ps [5] and better than 30 ps in 50 μm thick LGADs [6], and 16.6 ps in 20 μm thick sensor with 7 fC collected charge [7].

In addition to exceptional timing performance, trackers operating in the HL environment must withstand substantial radiation exposure. For example, the equivalent neutron fluences expected in the ATLAS experiment has been estimated to reach $8.3 \times 10^{15}$ $n_{eq}/cm^2$ [8]. In LGADs, radiation defects primarily cause doping compensation leading to gain degradation. Significant progress has been made in improving doping stability and reducing dark current through doped layer engineering and operation at reduced temperatures [9-11]. Nevertheless, the radiation tolerance of LGADs remains limited at fluences in the low $10^{15}$ $n_{eq}/cm^2$ range. Research is therefore extending beyond conventional Si technology to alternative materials, including GaN, diamond, SiC, and InAs/GaAs QDs, which may offer alternative mechanisms for achieving defect tolerance [4].

The relatively weak interaction of relativistic ionizing particles with matter creates a fundamental trade-off in Si trackers or LGADs: thinner detectors provide faster charge collection but generate less charge. Replacing the relatively slow charge drift process in semiconductors with three orders of magnitude faster light collection may alleviate this trade-off and enable excellent timing performance. The key material requirement for this approach is fast and efficient conversion of the energy deposited by ionizing particles into optical photons. Recently developed InAs/GaAs semiconductor quantum dot (QD) scintillators offer a promising alternative to direct-ionization detectors for ultrafast 3D tracking and other applications in high-energy physics and medical imaging. [12-16].

QD scintillation detectors (QDSD), based on a fundamentally different detection paradigm, can lead to improved timing performance and radiation hardness. In these devices, nanoscale heteroepitaxial QDs serve as artificial luminescent centers with a decay time of about 400 ps. They enable rapid conversion of deposited energy into photons that propagate through the GaAs matrix and are collected by a small, monolithically integrated photodetector. In addition, strong carrier localization within the QDs, which occupy only a small fraction of the detector volume, reduces carrier interactions with displacement defects, offering a potential mechanism for enhanced radiation hardness [17].

This paper is organized as follows. First, we present the QDSD design and the major processes defining its response to ionizing particles, then analyze the response of the QDSD, evaluate its projected performance characteristics, and compare them with those of LGAD. Next, we present the current performance to identify and understand the remaining design and processing challenges. Finally, we identify key directions for further QDSD development and optimization to achieve its full performance potential.

## 2. Detector Design, Fabrication and Operation Principle

The InAs QDSD consists of a GaAs semiconductor slab where the primary ionization process occurs, and embedded QDs acting as luminescence centers. This active scintillation volume is monolithically integrated with a photodetector (PD) to collect the luminescence. The conceptual scheme of a QDSD is shown in Fig. 1(a). The device processing is described in detail elsewhere [16, 18]. The critical steps include growth of shape-engineered self-assembled QDs, modulation p-type doping, metamorphic buffer growth to reduce defect density in the sequentially grown p-i-n PD and epitaxial lift-off release of the QDSD from the GaAs substrate.

The entire structure is grown in a single molecular beam epitaxy process. The current QDSD design, optimized for improved time resolution, incorporates 50 InAs QD layers with 400 nm period in a 23 μm thick GaAs waveguide. The self-assembled QDs with areal density of about $4 \times 10^{10}$ $cm^{-2}$ per layer are positioned between p-type modulation doping layers. This design spatially separates the ionized acceptors and holes mostly trapped in the QD layers, thus forming a built-in electric field of about 5 kV/cm [18]. This field drives minority electrons toward the positively charged QDs enabling rapid, ~1 ps electron drift to the QD layers followed by fast electron capture within approximately ~5 ps [19]. Hole diffusion is not explicitly considered, as the QDs are already occupied by holes under equilibrium conditions, with recombination sites further replenished by diffusion of particle-generated holes.

The $In_{0.35}Ga_{0.65}As$ composition of the p-i-n PD, grown on top of the GaAs waveguide, was selected to match its absorption spectrum to the QD luminescence [16]. A quaternary AlInGaAs alloy with a graded composition is used to mitigate 2.5% lattice misfit strain between the InGaAs PD and the GaAs matrix. This layer also serves as an optical coupler between the scintillating medium and the PD, while its wide bandgap ensures transparency to the QD luminescence [15].

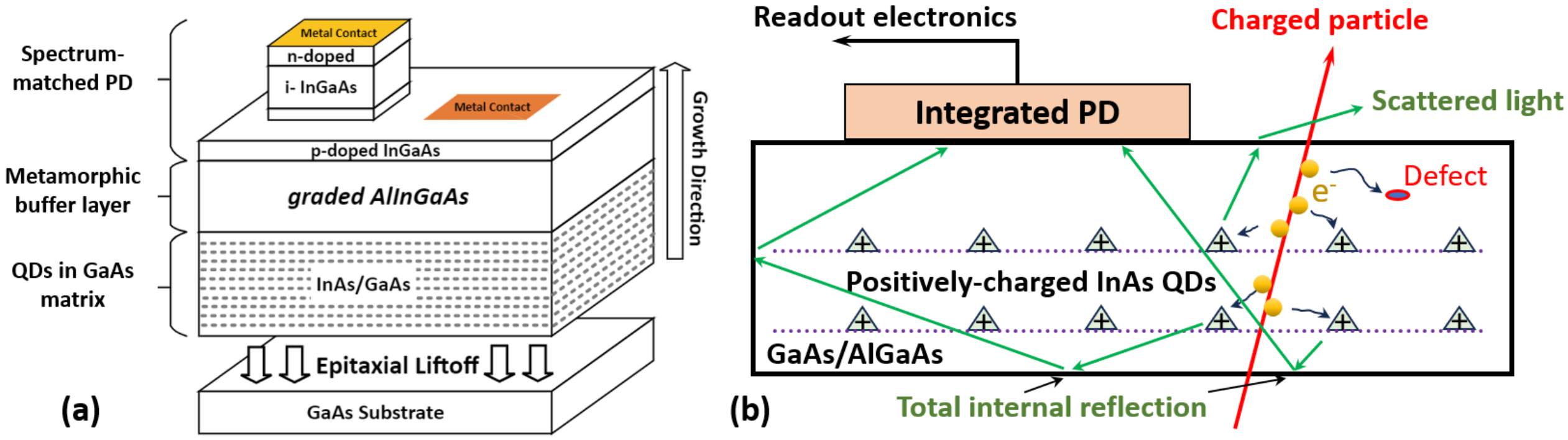

**Fig. 1.** (a) Concept design of InAs/GaAs quantum dot scintillation (QDSD). The pixel is defined by photolithography and wet etching. After QDSD processing, it is separated from the GaAs substrate by epitaxial liftoff process. (b) Operating principle of the QDSD. The QD luminescence signal is optically transmitted to a low-capacitance integrated photodiode.

The last critical step in the device fabrication is releasing the epitaxial structure from GaAs substrate by lateral etching of a thin AlAs sacrificial layer embedded into the structure, a process known as epitaxial lift-off [20]. This process yields a freestanding ~30μm thick scintillator-PD structure, which can be transferred to a low-index substrate, such as glass. The high refractive index of GaAs confines most emitted photons within the semiconductor through total internal reflection. At the GaAs/air interface, only photons within the 17° escape cone can exit the semiconductor, corresponding to an escape fraction of $1/4n^2 \approx 2\%$ due to high refractive index of GaAs $n = 3.5$.

The QDSD performance in the proposed detection scheme (Fig. 1b) relies on rapid radiative recombination in the QDs. Alternatively, electrons may be captured by defects and recombine non-radiatively, a process that can be enhanced by radiation defects formation and elevated temperatures.

The emitted photons propagate through the GaAs matrix and are collected by the integrated PD. The light collection efficiency depends on self-absorption, surface and interface scattering, and device geometry. [16, 18]. Previously reported absorption coefficients for InAs/GaAs scintillation structures are in the range of 0.5–1 $cm^{-1}$ [14, 18], suggesting that self-absorption is relatively insignificant in submillimeter-scale devices. Processing-related surface roughness and contamination, as well as defects at surfaces and interfaces, can introduce additional scattering and optical losses. At present, surface scattering appears to be the dominant loss mechanism in QDSDs, but it could potentially be mitigated through further technology development.

Fig. 2a shows a top-view of the QDSD with a low capacitance PD processed on top of the scintillator. The PD was wire-bonded directly to a printed circuit board of a broadband amplifier. Fig. 2b displays the QDSD response pulses generated by Am-241 alpha particles. The signals exhibit a scintillation rise time of approximately 150 ps and decay times as short as 300 ps for the highest-amplitude pulses. The observed decay time to our knowledge is shorter than that reported for any other scintillator.

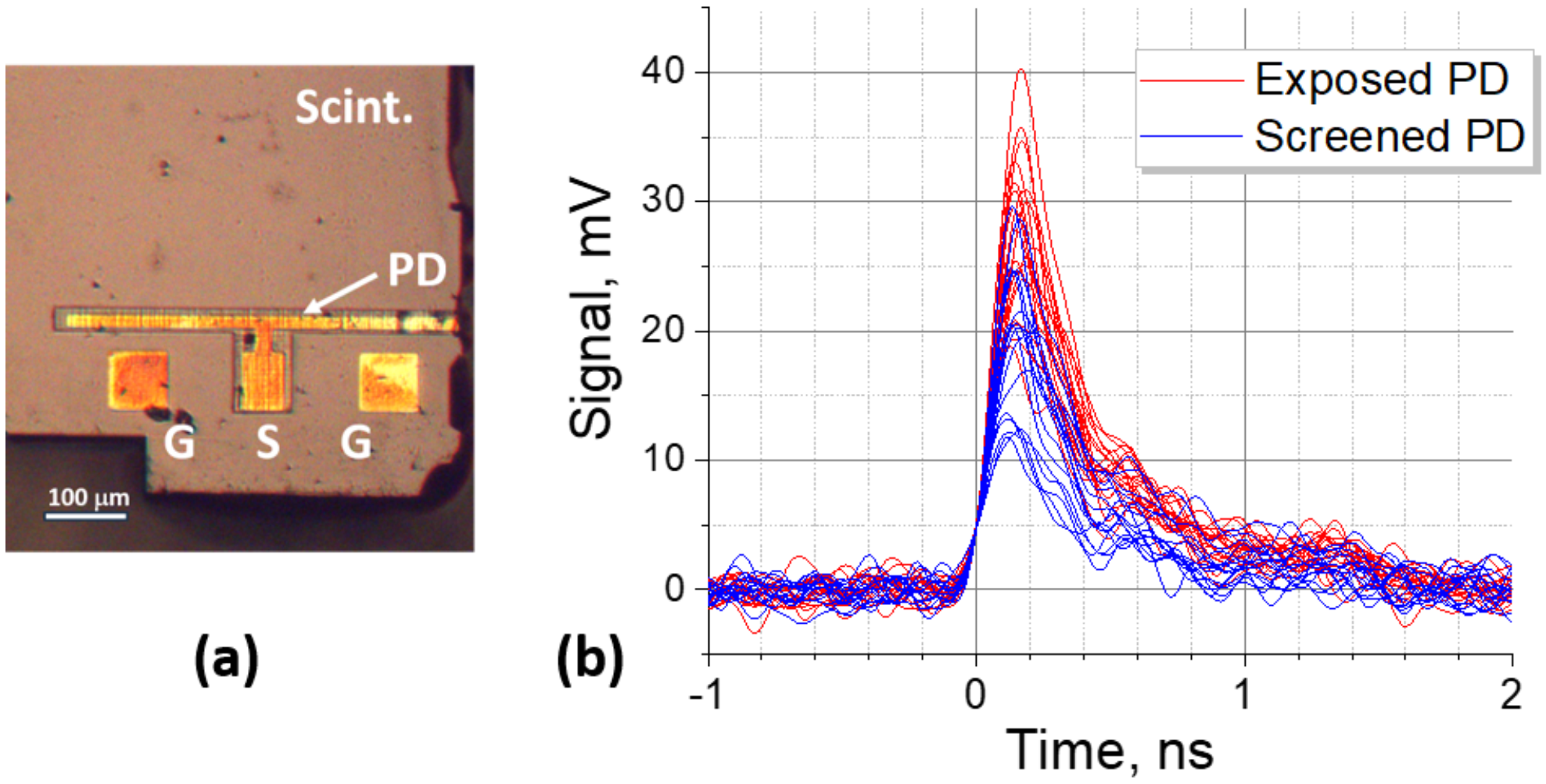

**Fig. 2.** (a) Top view of the integrated low-capacitance (~3 pF at zero bias) 30x500 $mm^2$ p-i-n photodiode (PD) with 0.7 μm thick $In_{0.35}Ga_{0.65}As$ i-region on top of the QD scintillator. Ground-signal-ground metallization enables RF probing of the device. (b) Experimental waveforms of the scintillation pulses excited in the InAs/GaAs QDSD by Am-241 alpha-particles, collected with the integrated p-i-n PD and amplified using 22 dB / 50 W / 4 GHz InGaP/GaAs HBT broadband amplifier (BBA). The superimposed traces correspond to measurements with the screened and exposed PD, representing scintillation-only and hybrid scintillation + direct conversion responses, respectively.

# 3. Signal Shape Simulation

## *3.1. Signal Formation in QDSD*

Signal formation in the QDSD has multiple stages including primary ionization of carriers in the semiconductor, thermalization, drift/diffusion and capture of these carriers in QDs, radiative recombination of the e-h pairs in the QDs, photon waveguiding and light collection in the integrated PD and formation of electric signal due to drift of charge carriers in the PD.

In GaAs, the passage of minimum ionizing particle (MIP) creates ~180 e-h pairs/μm as estimated with GEANT4 [21], which are thermalized and captured into QDs within less than 5 ps as noted in the previous section. Radiative recombination process with a decay time of 0.3-0.5 ns is the slowest process in the QDSD signal formation and therefore the dominant factor determining the detector‘s timing response.

The timing contribution of light collection in the structure was evaluated using Monte Carlo simulations based on optical ray tracing, as described elsewhere [18]. Although the optical propagation velocity in GaAs (~86 μm/ps) is much higher than carrier drift velocity (~0.1 μm/ps), photons generated far from the PD can undergo multiple reflections as they propagate through the GaAs matrix. This multimode waveguiding increases photon propagation times and optical losses. Fig. 3a shows the simulated photon propagation time to the PD needed to collect 50% and 90% of the scintillation photons as a function of the charged particle interaction position and scintillator thickness. Higher collection efficiency requires significantly more time to allow light exhibiting more reflections to be collected. For the parameters used in the simulations, an optical absorption coefficient of 0.5 $cm^{-1}$ and a scattering loss of 1% per surface reflection [18], optical collection time is determined primarily by the scintillator thickness, particularly for thicker detectors. Accordingly, Fig. 3b shows the dependence of the average photon collection time and the fraction of scintillation photons collected on the scintillator thickness, accounting for optical losses due to absorption and scattering. Notably, increased photon losses lead to shorter average collection times, although at the expense of detection efficiency. Overall, the photon collection time remains below 50 ps even for a scintillator thickness of 200 µm, an order of magnitude shorter than the scintillation decay time.

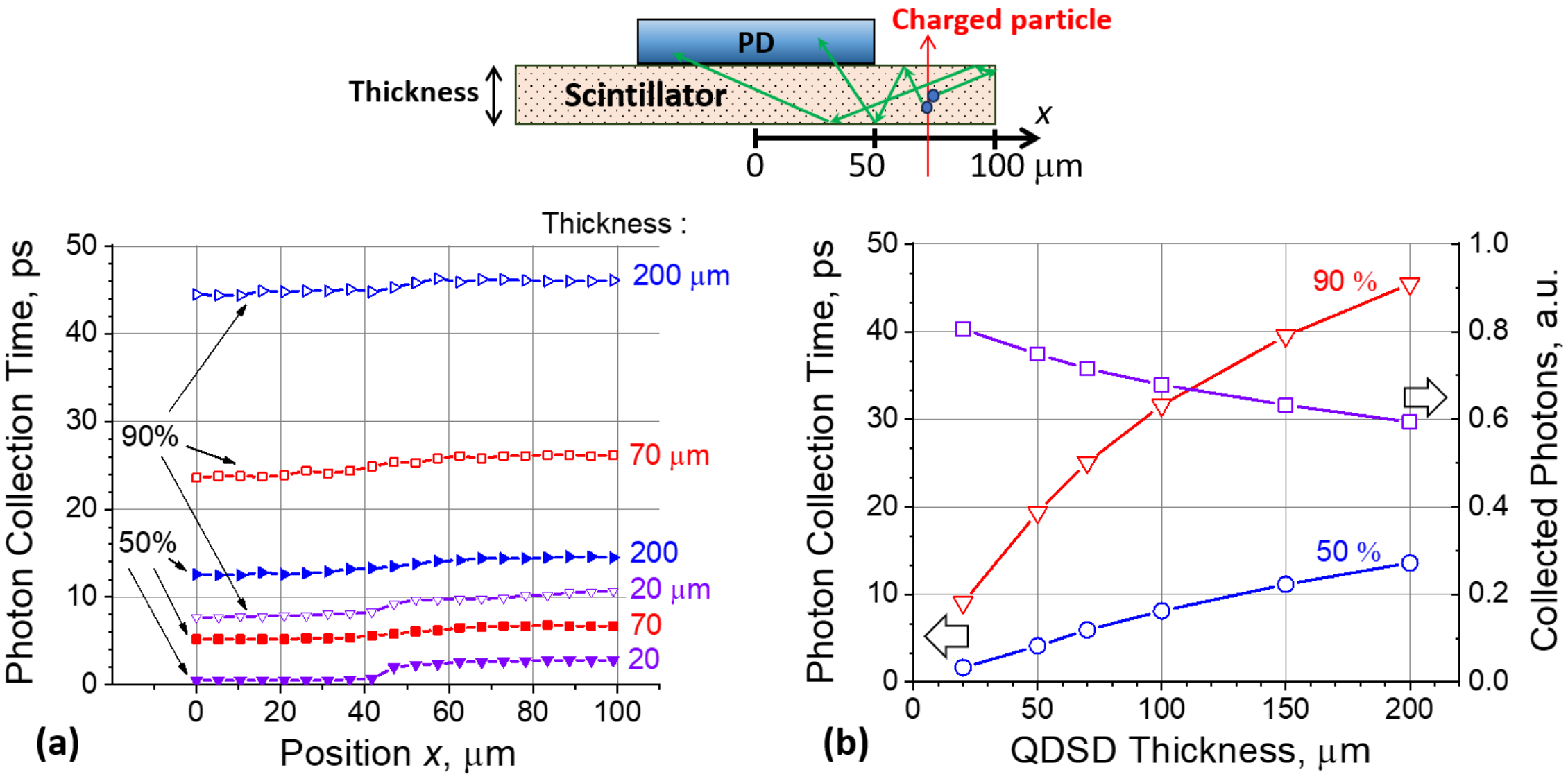

**Fig. 3.** (a) Monte Carlo simulations of the photon collection times corresponding to 50% (closed symbols) and 90% (open symbols) collection efficiency at the PD in a waveguiding structure vs. charged particle interaction position for three scintillator thicknesses. (b) Average photon collection times for 50% and 90% collection efficiency and the fraction of collected light as functions of scintillator thickness. Inset: Geometry of the simulations. The scintillator pixel has lateral dimensions of 200x200 $μm^2$, with the PD occupying one-quarter of the detector area. The simulations assume an optical absorption coefficient of 0.5 $cm^{-1}$ and a scattering loss of 1% per reflection.

Light collected by the integrated PD generates Ramo current almost instantaneously, with the charge fully collected by drift across the 1-3 µm thick diode within 20-60 ps, even accounting for the lower saturation velocity of holes. Consequently, the drift current closely follows the photon arrival times, and its convolution with the longer optical pulse produces negligible additional broadening. The resulting QDSD current pulse therefore exhibits a fast leading edge slope, with a rise time of 9-45 ps for scintillator thicknesses 20-200 µm, respectively, determined primarily photon collection at the integrated PD. The trailing edge follows an exponential decay with a time constant of 0.3-0.5 ns, reflecting the radiative lifetime of the QDs.

## *3.2. Signal Comparison to Si LGAD*

To illustrate the difference in signal formation in QDSD and LGAD it is useful first to compare the electric current generated by the detectors with two thicknesses for a minimum ionizing particle (MIP) (Fig. 4). For the comparison, we assume planar (or large pixel) detectors with normal MIP incidence. For the Si drift and LGAD detectors, simulations were performed using the Weightfield2 code [22] with its default material parameters [2]. For minimum ionizing particles (MIP) interactions in Si, we considered two cases: uniform energy deposition creating 95 e-h pairs/µm based on GEANT4 simulations in thick Si slices for detector current simulations, and the ‘MIP Landau’ interaction model for evaluating the contribution of Landau fluctuations to the timing resolution.

In a Si drift detector or a drift section of an LGAD, a particle ionization track produces electron-hole pairs which are accelerated in the material to their saturation velocities in the electric field of the detector. These processes add less than a picosecond to the signal jitter and can be neglected in this discussion. Further on, the electrons and holes travel in the detector field producing Ramo currents in the electrodes which are shown in Fig. 4 as a sum of two triangle shapes for electrons and holes. The peak current is largely independent of the thickness $d$, as the total generated charge is proportional to $d$, and the Ramo weighting field scales as $1/d$. As a result, thinner sensors provide shorter rise-times and are advantageous for timing applications [23].

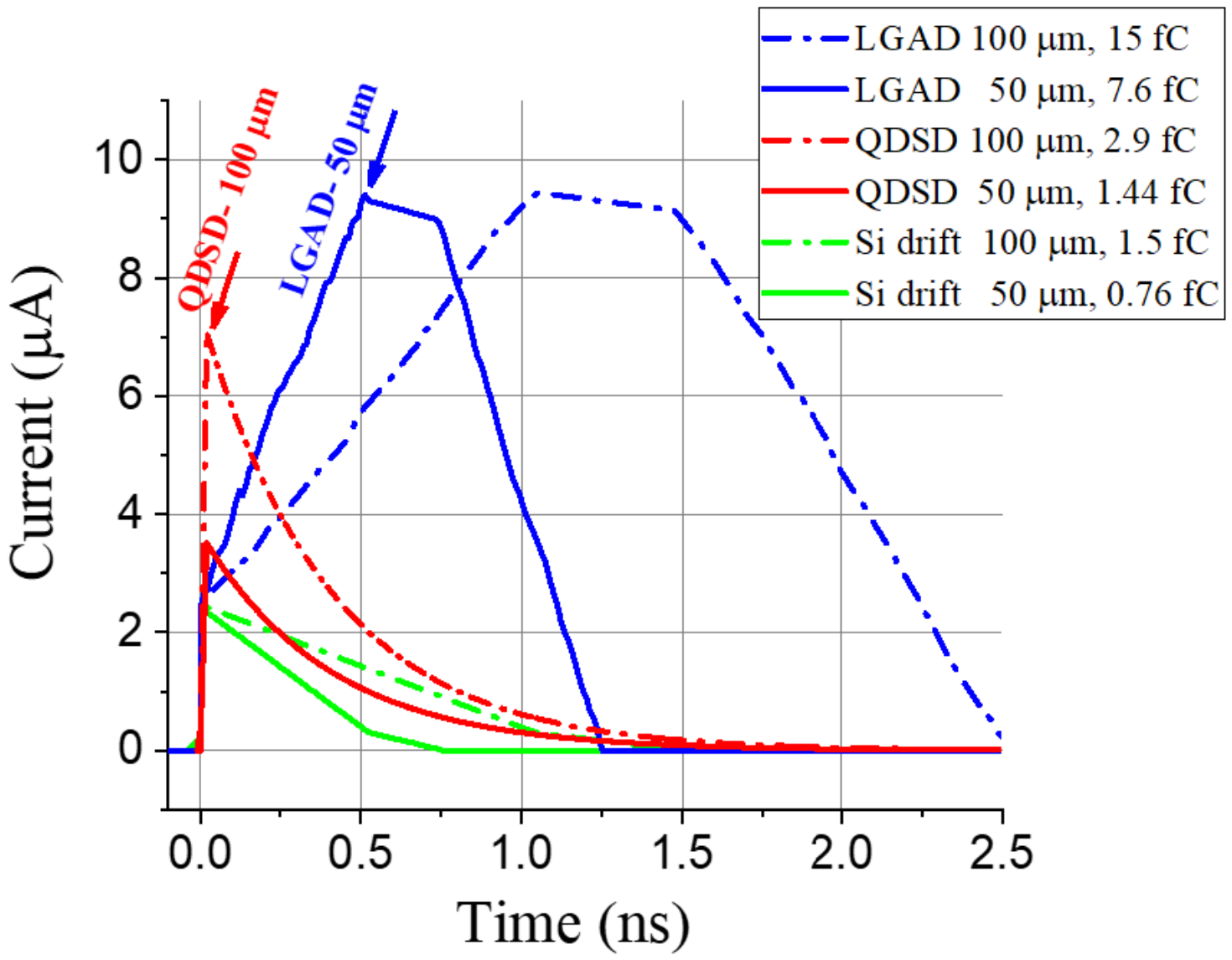

**Fig. 4.** Simulated MIP-induced currents from a QD scintillation detector with an integrated photodiode (400 ps decay constant), a Si LGAD (10× gain), and a non-amplified Si detector for two detector thicknesses under MIP excitation assuming uniform energy deposition with 180 and 95 pairs/µm for GaAs and Si, respectively, as calculated by GEANT4. Collected charges are specified in the legend. 100% collection efficiency is assumed for all the detectors. Arrows indicate the fastest detectors in this selection. Note that the total charge delivered to the readout circuit is 2.6 times higher in a 50 µm thick LGAD compared to a 100 µm QDSD due to 10x internal avalanche amplification.

In addition to a relatively thick drift region, an LGAD contains a high-field avalanche layer which multiplies the charge of the signal. Once the charged particles (electrons, for the polarity used in the simulation) enter the avalanche region, they initiate impact ionization, leading to avalanche multiplication. The avalanche build-up requires several tens of picoseconds, after which the generated secondary carriers (holes, for the simulated polarity) drift back through the silicon drift region, inducing the Ramo current on the LGAD terminals. This charge collection process results in a relatively slow rising edge of the current pulse (approximately 0.5–1 ns for the thicknesses shown in Fig. 4), which determines the detector's temporal resolution.

In contrast to LGAD, the QDSD current pulse has a fundamentally different shape and is largely independent of detector thickness offering the potential for superior timing performance. In the simulations, the QDSD response is modeled with a 20-45 ps rise time, determined primarily by photon collection at the integrated PD for 50-200 μm thick scintillator, respectively, followed by an exponential decay with a 400 ps time constant governed by the QD luminescence lifetime.

To further evaluate the temporal resolution of the devices, we assume the equivalent front-end circuit as shown in the inset of Fig. 5, with the detectors represented as current sources following traces in Fig. 4 and connected to a broadband amplifier (BBA). A total PD and input parasitic capacitance of 1 pF and an amplifier input impedance of 50 Ω are assumed, corresponding to an input $RC$ bandwidth of $(2\pi R_{in}C_{in})^{-1} = 3.2$ GHz. Fig. 5a compares the simulated voltage rising edges at the amplifier input (or output at unit gain) for the QDSD, LGAD, and conventional Si detector under MIP excitation. Three detector thicknesses are considered for each device to illustrate the dependence of the signal rise time on detector thickness. The voltage rising edge resembles charging the input capacitance by the detector current with simultaneous discharge with a time constant of $R_{in}C_{in} = 50$ ps. Importantly, thicker QDSDs and thinner LGADs provide improved timing performance.

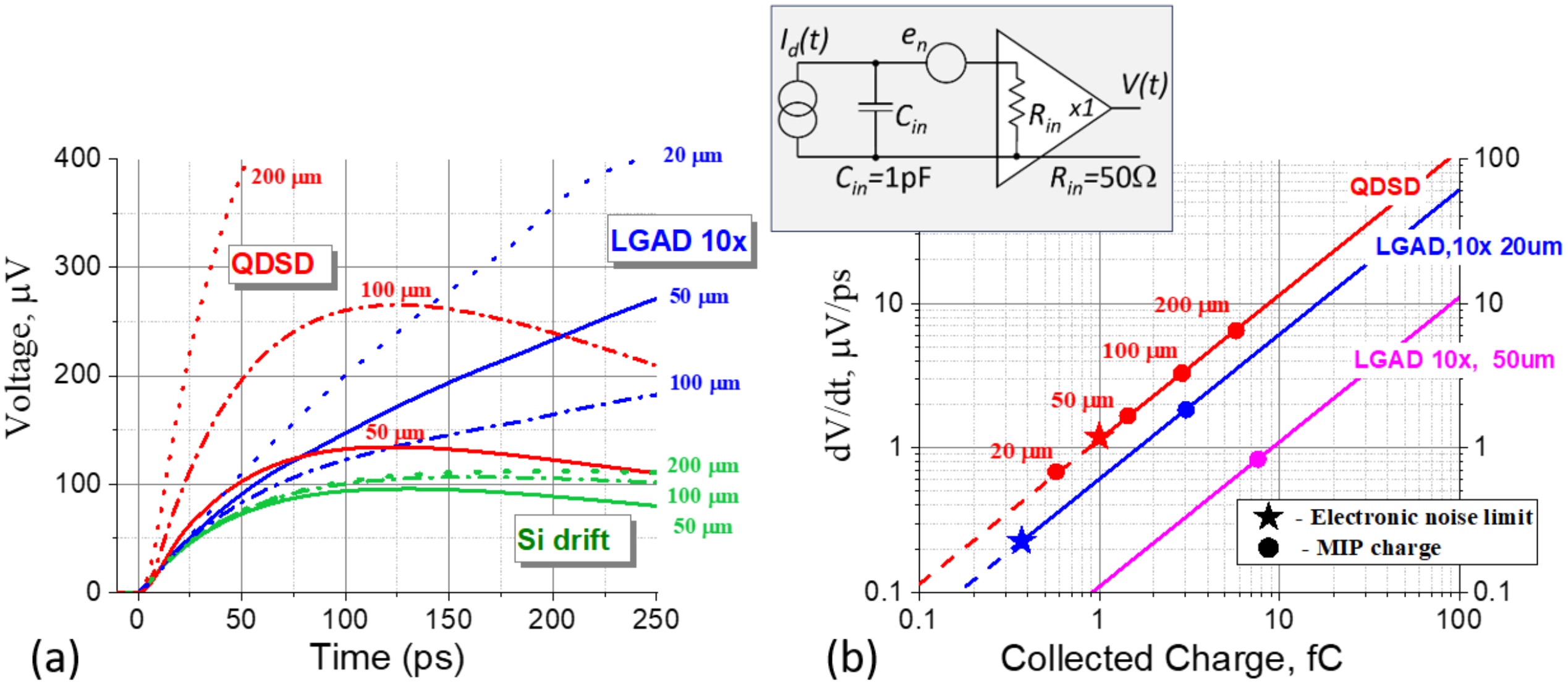

**Fig. 5.** (a) Simulated voltage signal on $C_{in}$=1 pF, $R_{in}$=50 Ω after a unit gain BBA from a QD scintillation detector with an integrated photodiode, a Si LGAD (10× gain), and a non-amplified Si drift detector for three detector thicknesses under MIP excitation. (b) Slew rates referred to the input vs. collected charge for the QDSDs and LGADs. The circles mark the collected charge for MIP interactions. Note that the collected charge is 10x of the deposited charge in the case of LGAD. The stars indicate electronic noise-limited collected charge corresponding to $\Delta V = 2v_n$. Inset: Equivalent circuit used to evaluate performance of the detectors.

Fig. 5b demonstrates the slew-rate dependence of the voltage signal on the collected charge for the QDSDs and LGADs. The $\Delta V/\Delta t$ was taken from the signal transition from 10% to 90% of its peak value to keep a consistency for different signal shapes. Circles represent the collected charge from MIP interactions at different detector thicknesses. For a given detector, the slew rate increases linearly with the collected charge. Unlike in LGADs, the effect of QDSD thickness on the slew rate arises almost entirely from the increase in deposited charge. A minor thickness-dependent variation in slew rate, resulting from changes in optical collection time, is reflected in the displacement of the MIP circles from the QDSD straight line, which assumes the current rise time of 32 ps. In contrast, the LGAD linear characteristics exhibit a pronounced dependence on detector thickness due to slower charge collection in thicker devices, favoring thinner detectors for timing applications.

It should be also noted, that though the total pulse duration in QDSD and 20 μm thick LGAD are both close to 0.5 ns (Fig. 4), the voltage slew rate from the QDSD is noticeably higher because of slower leading edge of the avalanche current.

### *3.3. Comparison of Noise Levels and Time Resolution*

To compare the time resolution of two types of detectors, we will use a simplified version of a general expression used in analysis of LGADs [1]:

$$\sigma_t^2 = \sigma_{Jitter}^2 + \sigma_{Landau}^2 + \sigma_{TimeWalk}^2 + \sigma_{Distortion}^2 + \sigma_{TDC}^2 \tag{1}$$

where the time resolution components correspond to different process: $\sigma_{Jitter}$ is due to the circuit electronic noise; $\sigma_{Landau}$ describes the irregularities of electron-hole pair formation; $\sigma_{TimeWalk}$ is the uncertainty of signal triggering time due to variations in pulse amplitudes; $\sigma_{Distortion}$ depends on the detector field nonuniformities; and $\sigma_{TDC}$ is digitization uncertainty due to discrete binning.

For fair comparison, we will disregard the three last terms. The impact of time walk, $\sigma_{TimeWalk}$ on temporal resolution can be rectified by the advanced methods of signal triggering like constant fraction, time-over-threshold discrimination or multiple sampling which significantly improve timing of signals with different amplitudes [2]. The distortion term, $\sigma_{Distortion}$ depends largely on a specific pixelation design rather than interaction physics. The contribution of time-to-digital converter binning, $\sigma_{TDC}$ is typically small, does not depend on the detector and can be disregarded for our purpose. It should be also noted that the three last terms tend to reduce with steeper risetime and will be less significant for the QDSDs. Therefore, we assume that the time resolution of the detectors is mainly limited by the electronic noise, and Landau noise:

$$\sigma_t^2 \approx \sigma_{Jitter}^2 + \sigma_{Landau}^2 \approx \left(\frac{v_n}{\Delta V/\Delta t}\right)^2 + \sigma_{Landau}^2 \ , \tag{2}$$

where $v_n$ is the noise voltage.

In case of the QDSD, the electronic noise is largely determined by the preamplifier as the integrated PD operates either at zero or low bias with low dark current negating the shot noise contribution. Therefore, we assume the electronic noise as governed by a 50 Ω broadband amplifier with a noise figure of 1 dB corresponding to the input-referred noise voltage spectral density of $e_n \approx 0.5\ \mathrm{nV}/\sqrt{\mathrm{Hz}}$. To find the RMS noise voltage $v_n$, we further assume the amplifier bandwidth (BW) corresponds to 10-90% signal risetime $\Delta t = 63$ ps, which is independent of charge and thickness (Fig 5a):

$$BW = 0.35/\Delta t, \quad \text{and} \quad v_n = \sqrt{e_n^2 \cdot BW}\,. \tag{3}$$

Thus, the signal and noise bandwidths can be matched to minimize the electronic jitter. For the QDSD, the signal bandwidth of 5.6 GHz is slightly wider than the RC bandwidth and is therefore used as the effective noise bandwidth. The resulting noise voltage calculated using Eq. (3) is 38 μV at the amplifier input and is independent of QDSD charge and thickness.

The same approach was used to evaluate the electronic bandwidth and noise for LGADs. In this case, due to slower 10-90% signal risetime ($\Delta t$= 190 ps and 450 ps for 20 μm and 50 μm Si, respectively), the noise voltage was reduced due to the narrower bandwidth according to (4). For all the devices, the values of minimum charge for timing measurements were assumed as the 10-90% risetime signal sweep equal to twice the noise voltage, $\Delta V = 2v_n$ , and are shown in Fig. 5b as stars. The corresponding detector thickness-dependent curves for the electronic noise-limited time resolution or jitter with the BBA front end is shown in Fig. 6.

For LGADs, another major noise contribution to timing uncertainty is Landau noise, which arises from nonuniform ionization along the path of high-energy particle [24]. The Landau noise-limited time resolution calculated using the Weightfield2 code as a function of LGAD thickness is shown in Fig. 6. Landau fluctuations affect both signal amplitude and pulse shape resulting in a strong dependence of time resolution on the trigger level [5, 25], even when a constant fraction discriminator (CFD) is used to suppress amplitude-related timing variations. The optimum CFD level reflects a trade-off between reducing electronic jitter and increasing the Landau contribution as the CFD level rises. For the comparison presented here, we use a CFD=20%, which may be somewhat lower than the optimum value for achieving the best resolution [5]. The Landau-limited resolution calculated for a 30% CFD level is also shown for comparison. Experimentally determined values, indicated by symbols [2, 26, 27], fall between the two simulated curves supporting the validity of the simulations. The combined time resolution accounting for both electronic jitter and Landau fluctuations at a CFD fraction of 20% is shown by the solid line with symbols in Fig.6.

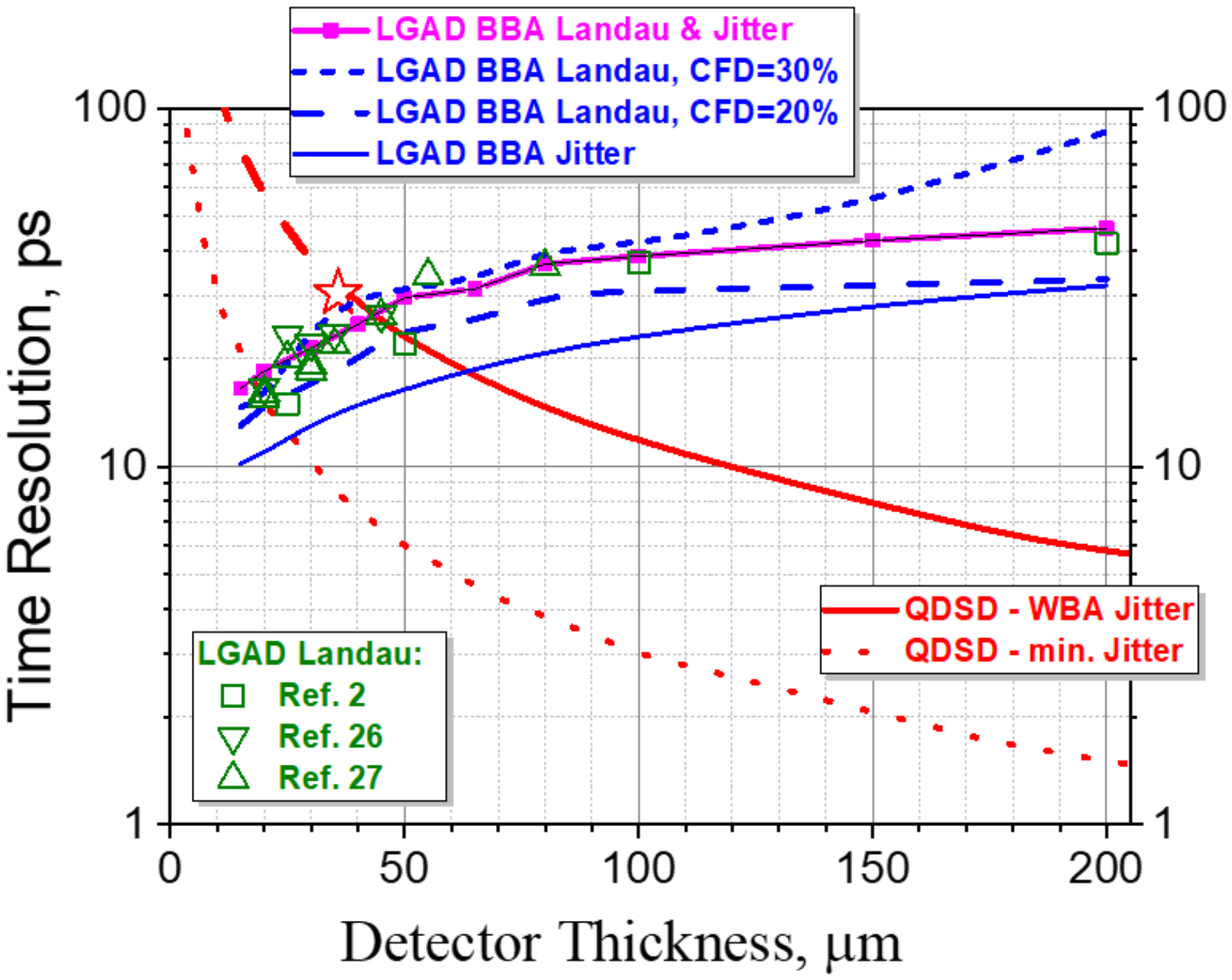

**Fig. 6.** Comparison of the MIP time resolution of InAs/GaAs QDSD and Si LGAD (10× gain). Solid lines: electronic jitter with a BBA front end assuming $C_{in}$=1 pF, noise bandwidth matched to the signal rise time. The star marks the QDSD electronic noise-limited collected charge corresponding to $\Delta V = 2v_n$. Dotted line: minimum achievable QDSD time jitter calculated using Eq. (4). Dashed lines: LGAD Landau noise-limited resolution with two CFD trigger levels. Solid line with symbols: combined LGAD time resolution (Eq. 2) with 20% CFD trigger level. Symbols: Experimentally measured Landau noise from Ref. [2,26,27].

Recent studies have shown that simulations may overestimate the Landau noise as fluctuations can be smoothed by space-charge screening effects and gain saturation [27]. Nevertheless, Landau term generally remains the dominant limitation on LGAD time resolution. In contrast to the direct-conversion detectors, the scintillation process effectively averages out the Landau ionization nonuniformities, suppressing fluctuations in the detector pulse shape. Although some variation in signal amplitude may remain, its effect on timing can be reduced using a CFD. Consequently, further improvements in QDSD time resolution may be achieved by reducing electronic jitter through optimization of the signal bandwidth.

Lower timing jitter may be achieved using charge sensitive amplifier (CSA) instead of a BBA measuring the signal centroid rather than the leading edge [24]. In this approach, the reduced circuit bandwidth lowers the electronic noise while increasing the signal amplitude, thus improving the signal-to-noise ration. To minimize jitter $\sigma_{Jitter}^{min}$, the amplifier bandwidth or peaking time should be matched approximately to the signal duration $t_s$. and then [24]:

$$\sigma_{Jitter}^{min} = \frac{e_n C_{in}}{Q_{coll}} \sqrt{\frac{3t_s}{8}}, \tag{4}$$

where $Q_{coll}$ is the collected charge. For the QDSD, the signal duration will be about twice the exponential decay time of the QD luminescence $t_s = 2\tau_{\mathrm{QD}} = 0.8$ ns. At high frequencies, the dominant noise contribution in a CSA is the series voltage white noise, determined by the amplifier input voltage noise and the detector's series resistance ($e_n$ in the circuit in Fig. 5). We assume it again at 0.5 nV/$\sqrt{}$Hz that corresponds, representative of noise spectral density of a low-noise JFET [28]. The projected curve for QDSD for minimum jitter is shown by the dotted line in Fig. 6. This curve represents the idealized timing performance achievable with 100% detection efficiency and may be approached using a sufficiently fast, low-noise CSA.

Although a similar approach can be applied to LGADs, reducing the bandwidth to optimize the amplifier peaking time and minimize jitter also increases the Landau noise contribution [24], thus degrading the overall time resolution. Furthermore, the slower signal leading edge resulting from reduced bandwidth inevitably increases the contributions of the last three terms in Eq. (1). Therefore, bandwidth optimization depends on multiple experimental parameters but is unlikely to change the overall trend presented in Fig. 6.

For MIPs and the parameters used, the QDSD is expected to provide higher time resolution than LGAD at tracker thicknesses greater than 40 μm. The signal shape from QDSD does not change with thickness due to fast optical charge collection, nor does it add to the capacitance or electronic noise, it simply provides higher signal amplitude. Therefore, it is reasonable to expect time-resolution reaching 10 ps and below for MIPs in thicker than 120 μm QDSD with overall efficiency of 100% or twice as thick if efficiency drops to 50%.

In LGADs, the collected charge can also be increased by raising the avalanche gain through a higher electric field applied to the device. This can improve the signal-to-noise ratio and reduce jitter. However, the noise spectral power density increases with a cube of the multiplication factor [29] limiting the useful gain range. Moreover, the Landau noise is largely independent of avalanche gain [2], although the increased signal amplitude may permit a lower trigger threshold and improve timing.

In practice, LGAD gain is generally kept below 20x, particularly when room-temperature operation and high radiation tolerance are required [26].

## 4. Experimental Evaluation of QDSD

Time resolution is further evaluated experimentally. Although the fundamental operating principles of QDSDs are relatively well-understood and were previously evaluated, several technological challenges remain. These include: (1) the limited thickness/volume of the scintillator imposed by the relatively slow and costly epitaxial growth of InAs QD heterostructures; and (2) the relatively low overall conversion efficiency of the detector. Therefore, it is important to assess both the current and projected performance of QDSDs and to identify practical pathways for further improving their performance.

The thickness of current QDSD devices is limited to 20-30 μm which is insufficient for MIP measurements due to low signal-to-noise ratio. Therefore, we use strongly interacting alpha particles for experimental evaluation. Their high energy deposition enables a substantial amount of charge to be generated and collected even in the thin scintillator layer. We first determine the dependence of the time resolution on the collected charge and then use these measurements to evaluate the overall conversion efficiency of the QDSD.

### *4.1. Jitter in QDSD*

The p-i-n PD was monolithically integrated on top of a 23 μm thick QD scintillator and designed with a small footprint (30x1000 $\mu m^2$) to minimize its capacitance (Fig. 2a). The QDSD, can be operated in either photovoltaic or photoconductive mode, with the latter providing a faster response at the expense of increased dark current under bias and, consequently, higher shot noise. The relatively high defect density associated with the metamorphic growth of the PD resulted in a high dark current density of 0.3-1 $mA/cm^2$ under 3-5 V reverse bias. Therefore, in the experiments reported here, the PD operated under zero-bias conditions resulting in a slightly higher capacitance of 3 pF while maintaining a detector noise level substantially below that of the amplifier.

The detector was wire-bonded directly to a PCB with a 50 Ω broadband amplifier with a gain of 22 dB and a 5 dB noise figure. The amplified signal was recorded by a 20 GSa/s oscilloscope with a bandwidth of 4 GHz.

An Am-241 alpha particle source (kinetic energy 5.5 Mev) was positioned close to the top surface of the detector. The range of alphas in GaAs is close to 19 μm at their maximum energy, so they are expected to be fully stopped within the detector. In the experiments conducted in air, the alpha particle energy drops to about 4.4 MeV due to ionization losses in the protective source coating and air, corresponding to a range of about 14 μm. The relatively large source size and energy attenuation in air led to substantial variations in the deposited energy and, consequently, in the collected charge.

Two measurement configurations were employed to distinguish the scintillation and hybrid scintillation + direct conversion responses [16]. In the first configuration, the alpha particles irradiated both the PD and the underlying QD scintillator, enabling simultaneous direct conversion in the PD and detection of the scintillation signal. In the second configuration, the PD was shielded from the alpha particles while the QD scintillator remained exposed, such that the measured signal originated predominantly from QD scintillation. The resulting pulses from the two configurations were used to evaluate the detector response and timing jitter.

The signal waveforms from alpha particle irradiation for the exposed and screened PD configurations are shown in Fig. 2b, and the corresponding histograms of the risetime and fall-time exponent are shown in Fig. 7a, b. The pulse amplitudes in the exposed PD configuration are visibly higher owing to nearly 100% collection efficiency of charge generated in the p-i-n diode by direct ionization. This direct conversion component contributes about 9 fC to the collected charge in the 0.7 μm $In_{0.35}Ga_{0.65}As$ i-region of the PD for normally incident alpha particles. The pulses from the scintillation and hybrid scintillation + direct conversion responses exhibit very similar shapes with an average 10-90% risetime of 149 ps, which is primarily limited by the detector-BBA RC bandwidth. The slightly longer fall-time exponent (424 ps) observed for the scintillation signal with the screened PD indicates the faster response of the direct-conversion PD signal.

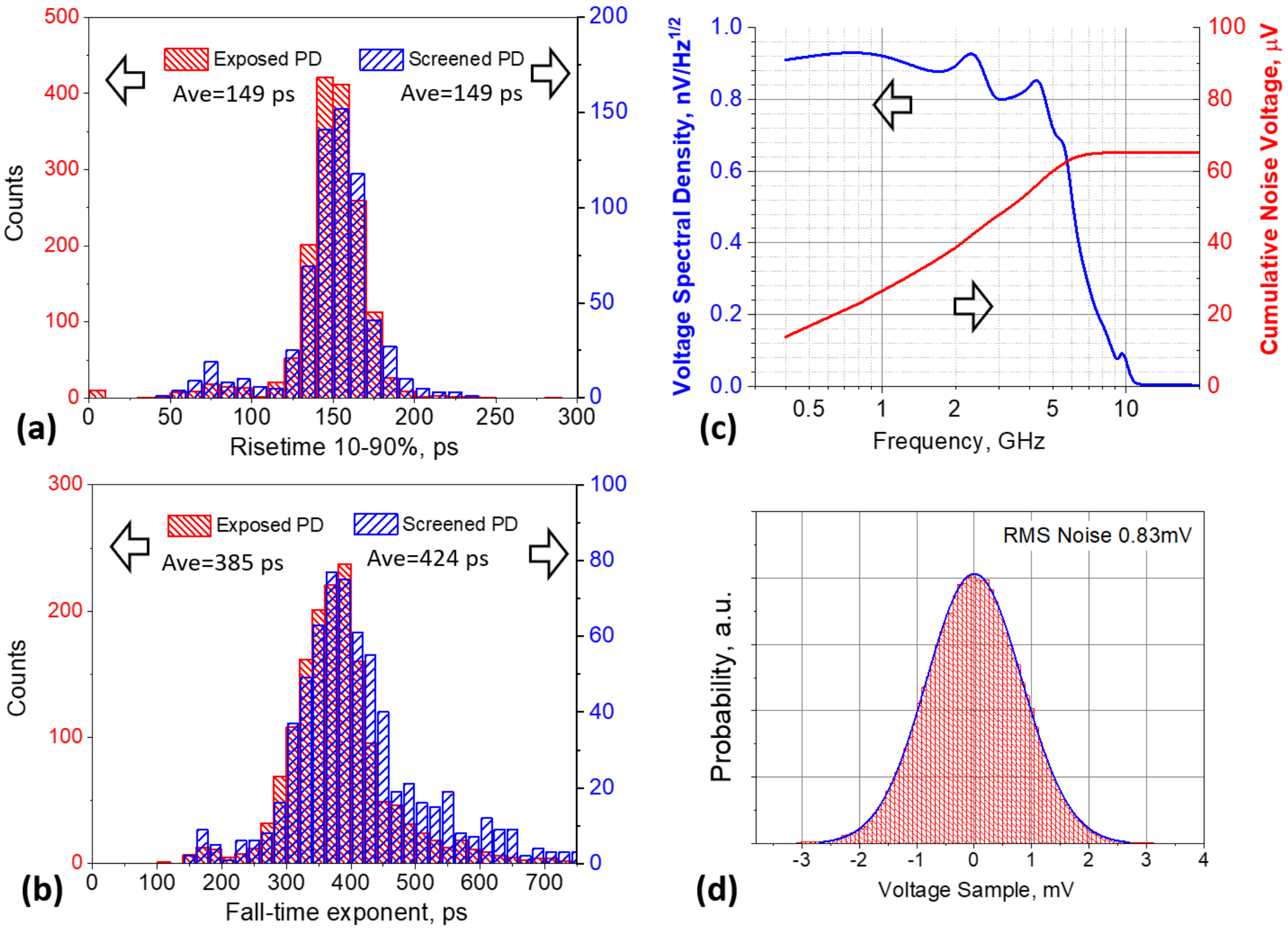

**Fig. 7.** Histograms of (a) 10-90% risetime and (b) fall-time exponent of the QDSD signals generated by Am-241 alpha-particle irradiation with screened or exposed integrated PD. (c) Input-referred noise voltage spectral density and cumulative noise calculated from the same signal waveforms prior to alpha-particle triggering. (d) Histogram of the oscilloscope voltage values measured at the broadband amplifier (BBA) output, showing Gaussian noise distribution with an RMS value of 0.83 mV corresponding to the input-referred RMS noise of 66 μV.

The portions of the signal traces preceding the alpha-particles trigger were also used to quantify the system noise. Fig. 7c shows the input-referred voltage noise spectral density and the corresponding cumulative voltage noise. The measured noise spectral density, $e_n$ , closely matches that specified for the InGaP/GaAs HBT amplifier used in the measurements, which has a noise figure of 5 dB and an input-referred voltage noise $e_n \approx 0.8\ \mathrm{nV}/\sqrt{\mathrm{Hz}}$ . As expected, the zero-biased PD does not contribute significantly to noise. Integration of the noise spectrum yields the cumulative noise voltage of 66 μV, in good agreement with the RMS noise obtained from the histogram of signal levels sampled by the oscilloscope before alpha-particle trigger. The input-referred RMS noise of 66 μV is slightly higher than the 50.3 μV expected from the BBA for a 4 GHz bandwidth, likely due to a somewhat wider effective bandwidth of the measurement system.

We further evaluated a jitter-limited time resolution for each recorded alpha-pulse according to the Eq. (2) with the results presented in Fig. 8. The simulated response from Section 3.3 is shown by solid lines for three values of total input capacitance. The approximately 10 fC higher collected charge in the exposed-PD configuration results from the high charge collection efficiency of the directly ionized PD. Because the scintillation and hybrid (scintillation + direct conversion) waveforms exhibit similar rise times, the measured time resolution dependence on collected charge follows the same trend in both configurations. Sub-10 ps resolution is obtained for collected charges above 10 fC, resulting from the combination of a fast rising edge and high pulse amplitude. Therefore, the overall conversion efficiency is a critical parameter for improving the time resolution for weakly ionizing interactions.

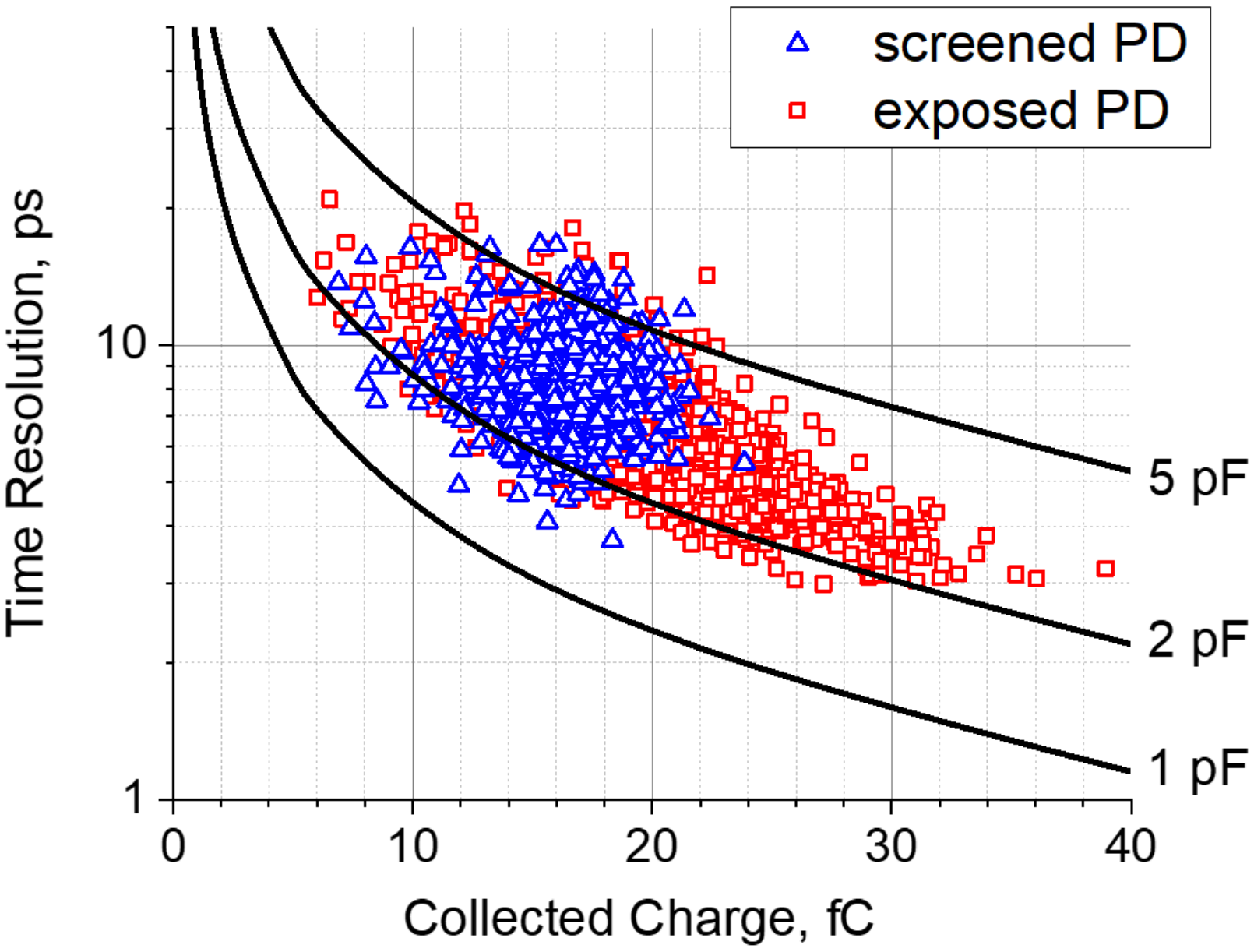

**Fig. 8.** Time resolution (jitter) of the vs. collected charge determined from alpha-particle irradiation of the QD scintillator with the integrated PD either screened or exposed. The lines show the simulated jitter using the current waveforms in Fig.2b for the broadband preamplifier with a 4 GHz bandwidth and a 5 dB noise figure.

### *4.2. QDSD Efficiency and Energy Resolution*

To evaluate the QDSD conversion efficiency and its potential for calorimetric applications, devices were fabricated with large $0.3 \times 0.3$ $mm^2$ PDs to minimize optical losses in the waveguiding portion of the detector. The fully fabricated QDSDs were flip-chip bonded to a PCB using solder bumps, with the scintillator exposed to incident alpha particles while protecting the PD from direct ionization (Fig. 9a). To further limit waveguiding [16], a ø50 μm aperture was used to collimate the alpha particles from a source into the area underneath the PD. Because the detector capacitance was approximately 15 pF, relatively slow, low-noise readout electronics consisting of a charge-sensitive amplifier followed by a 1 μs shaping amplifier were used. The readout board with a mounted device was placed inside the vacuum chamber to prevent air ionization.

Fig. 9b shows the histogram of collected charge response obtained using an Am-241 calibration-grade alpha source (0.1 μCi, 25 mm diameter) with an energy spread of 0.3% FWHM. The response is compared with the smaller source employed in the timing experiments (1 μCi, 2.5 mm diameter), both in vacuum and in air, demonstrating the energy loss caused by the source protective coating and air. The alpha-particle energies and FWHM values of the two sources were measured in vacuum using a commercial Si charged-particle detector, with the results shown in the figure.

The response to the 5.5 MeV source in vacuum exhibits two distinct peaks: a high energy peak with a mean collected charge of $1.92x10^5$ electrons and a lower energy peak with a mean of $8x10^4$ electrons, the latter is attributed to charge collection from the periphery of the PD, as discussed previously [15, 16]. The main peak corresponds to the scintillation response, for which most of the emitted light reaches the PD after zero or one reflection at the surface. This peak is relatively narrow, with an FWHM of 4.4%. Using a mean charge generation energy of 4.22 eV/pair in GaAs [30] and the nominal alpha particle energy or 5.48 MeV, the overall efficiency of the QDSD is estimated to be 14.8%.

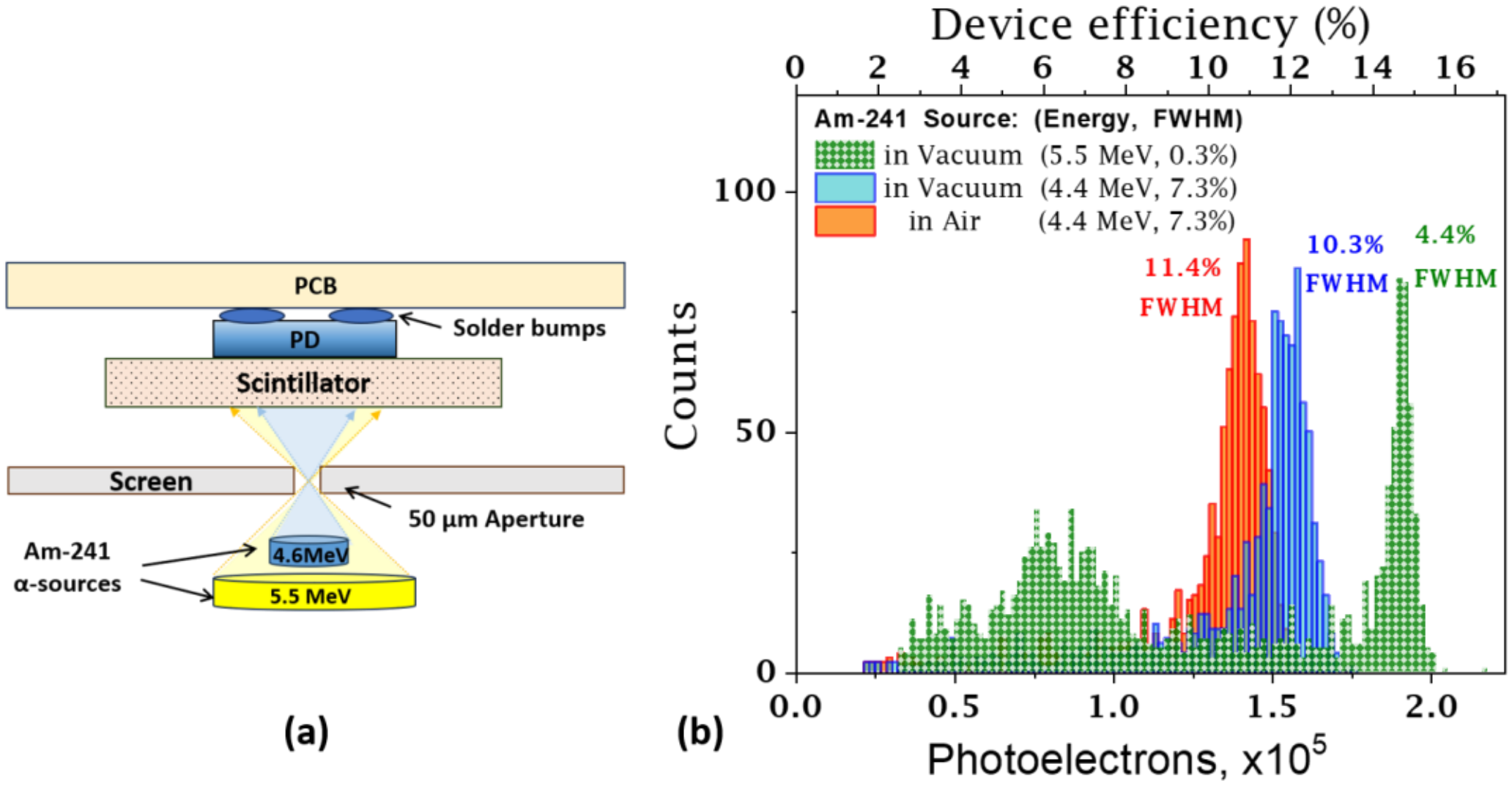

**Fig. 9.** (a) Experimental setup for measuring the alpha-particle response of the QDSD flip chip bonded to a PCB to evaluate its conversion efficiency and energy resolution. A 50 μm aperture in the screen was used to selectively expose the central region of the PD to alpha particles from either of two Am-241 sources. (b) Response histograms obtained from the same device under three different measurement configurations, demonstrating improved energy resolution with targeted excitation. The source alpha-particle energy and FWHM are shown in parenthesis. The overall device charge collection efficiency shown for the 5.5 MeV alpha particles was 14.8%, assuming 4.22 eV/pair charge generation in GaAs.

Several approaches for improving the conversion efficiency are discussed in the following sections. It is important to note that, under the conditions specified for Fig. 6, achieving a 10 ps jitter for MIPs requires a collected charge exceeding 3.5 fC. At the measured QDSD efficiency, obtaining this charge would require a scintillator thickness of approximately 750 μm with the BBA front end. This thickness could be reduced to just over 200 μm by using a low-noise charge-sensitive amplifier with a peaking time of 0.8 ns.

### *4.3. Radiation Tolerance*

Permanent degradation of detectors caused by exposure to energetic particles is primarily associated with the formation of displacement defects, which can alter doping characteristics and increase carrier generation/recombination rates in semiconductors. Displacement damage is typically quantified in terms of non-ionizing energy loss (NIEL) deposited by energetic particles in a specific material and can be further scaled to an equivalent fluence of 1 MeV neutron, expressed in $n_{eq}/cm^2$.

In non-amplified Si strip detectors, the degradation is primarily manifested as a reduction in the collected charge and has been reported to decrease by approximately a factor of two at fluences of $(2÷3)x10^{15}$ $n_{eq}/cm^2$ in Si and SiC diodes [31-33].

In LGADs, which incorporate a highly doped, high-field avalanche amplification region, displacement defects cause gain degradation and an increase in dark current limiting the equivalent fluences below $10^{15}$ $n_{eq}/cm^2$ [3, 10, 11]. Compensating for the gain loss requires a significant rise in the bias voltage, which further increases the dark current and associated noise, which can be partially mitigated by reducing the operating temperature. Recent results with optimized doping design demonstrate thin LGADs with a time resolution of 22 ps and radiation tolerance up to $2.5x10^{15}$ $n_{eq}/cm^2$ [34].

Similarly, NIEL-induced displacement damage in QDSD can limit detector performance. Unlike LGADs, displacement damage in QD scintillator material primarily reduces the photoluminescence (PL) efficiency by increasing the density of non-radiative carrier recombination centers. The degradation of PL intensity with increasing displacement damage is shown in Fig. 10a for 1.0 or 1.5 MeV MeV $H^+$ implantation at room temperature. In these experiments, three QD layers were positioned within 2 μm of the surface to establish uniform energy deposition by the low energy protons. The displacement damage produced by the proton beam is also quantified in terms of the 1 MeV neutron equivalent fluence in GaAs, as

$$\varphi_{n,1MeV} = \frac{NIEL_p}{NIEL_{n,1MeV}} \varphi_p = 93.2 \cdot \varphi_{p,1MeV} \, ,$$

where for protons in GaAs: at 1 MeV is $NIEL_{p,1Mev} = 49.4 \, \text{keVcm}^2/\text{g}$ and at 1.5 MeV is $NIEL_{p,1.5Mev} = 34.4 \, \text{keVcm}^2/\text{g}$ [35-37], and the value for 1 MeV neutron NIEL is 0.53 $\text{keVcm}^2/\text{g}$ [38, 39].

In QD heteroepitaxial structures, the QDs occupy less than 0.1% of the scintillator volume; therefore, most radiation-induced defects are formed in the barrier material. As noted above, minority electrons are captured by positively charged QDs within a few ps, thereby reducing their probability of recombination at defects in the barrier. However, electrons can thermally escape from the QDs back into the barrier, as illustrated in Fig. 10b, where they may subsequently recombine non-radiatively at a defect. At room temperature, an electron can undergo multiple capture and escape events before either recombining within a QD and generating a scintillation photon or being lost through recombination at a defect [17]. The relatively high escape rate therefore results in poor radiation tolerance of InAs/GaAs QD scintillator structures, with significant degradation observed at equivalent neutron fluences as low as approximately $6x10^{13}$ $n_{eq}/cm^2$ as illustrated in Fig 10a.

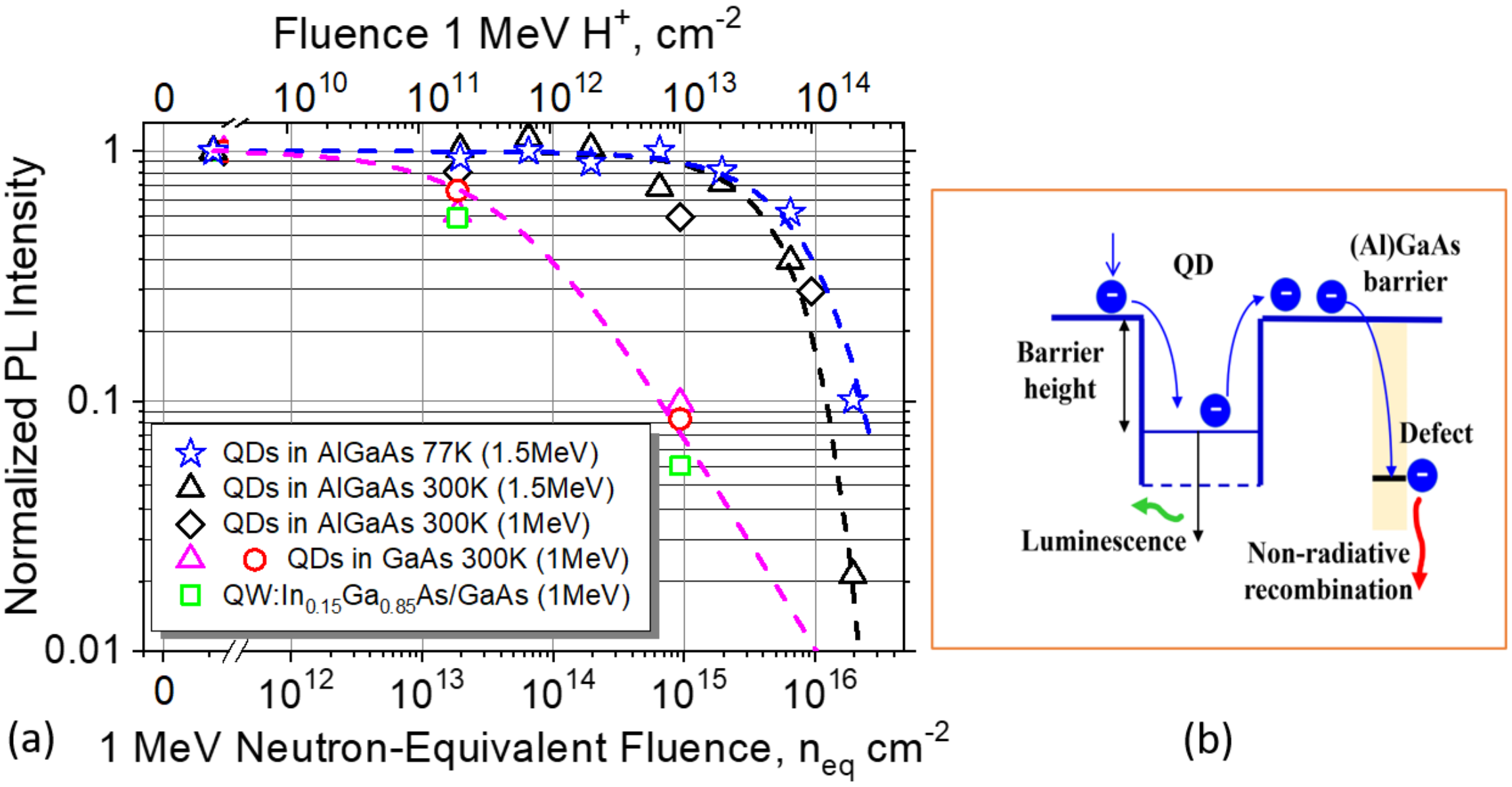

**Fig. 10**. (a) Degradation of InAs QD photoluminescence hosted in GaAs and higher barrier AlGaAs with 1 or 1.5 MeV proton irradiation. An InGaAs quantum well degradation is shown for comparison. The values of 1 MeV neutron equivalent fluence are shown on the bottom axis. The dashed lines are drawn to aim the eye. (b) Illustration of electron capture to a QD and escape from a QD to the barrier with a probability of further capture by non-radiative defect. The barrier height determines the escape rate and thus the radiation hardness and the scintillator operation at elevated temperatures.

Increasing electron localization in QDs either by using a higher barrier or by reducing the operating temperature, can significantly improve radiation tolerance. Fig. 10(a) demonstrates an approximately two orders of magnitude improvement in radiation tolerance for the $InAs/Al_{0.2}Ga_{0.8}As$ QD system with a wider barrier. The PL efficiency decreases by a factor of two at an equivalent fluence of $5×10^{15}$ $n_{eq}/cm^2$ at room temperature and $8×10^{15}$ $n_{eq}/cm^2$ at liquid nitrogen temperature. This enhanced radiation tolerance is primarily attributed to stronger quantum confinement resulting from the higher potential barrier, reaching up to approximately 450 meV, which effectively suppresses thermally activated carrier escape and subsequent nonradiative recombination pathways [17].

Formation of radiation defects can also affect the performance of the integrated PD, similarly to a Si strip detector. Although the overall effects of radiation damage, such as carrier trapping and increased dark current, are expected to be similar in both materials, the QDSD operates at zero bias, resulting in substantially reduced noise degradation.

## 5. Comments on QD Scintillation Tracking Detector Design

As noted previously, two major technological challenges are the limited detector thickness and the relatively low overall conversion efficiency of the detector.

### *5.1. Increasing Detector Thickness*

QDSDs are currently fabricated as thin film heterostructures by molecular beam epitaxy (MBE) followed by epitaxial lift-off from the substrate. As discussed in Section 3.3, the thickness of the current generation of QDSDs (20-25 µm) is insufficient to generate enough scintillation light from MIP interactions to achieve a time resolution of ~10 ps. This limitation is primarily associated with the MBE technology, which is currently the only established method for producing high-quality self-assembled InAs QDs. A typical and near-optimal MBE growth rate of approximately 1 µm/h makes the production of films tens of micrometers thick both time-consuming and costly. Moreover, increasing the thickness can progressively lead to defect formation and degradation of the surface morphology.

Although MBE growth of semiconductor structures thicker than 10 µm is uncommon, 30 µm thick X-ray detectors have been demonstrated [40], indicating that there is no fundamental thickness limit imposed by the MBE technique. Based on these results, it is reasonable to hypothesize that high-quality QD heterostructures with thicknesses of 50–100 µm could be achieved. However, increasing the detector thickness alone may not be sufficient, as maintaining or improving the overall conversion efficiency remains an important challenge.

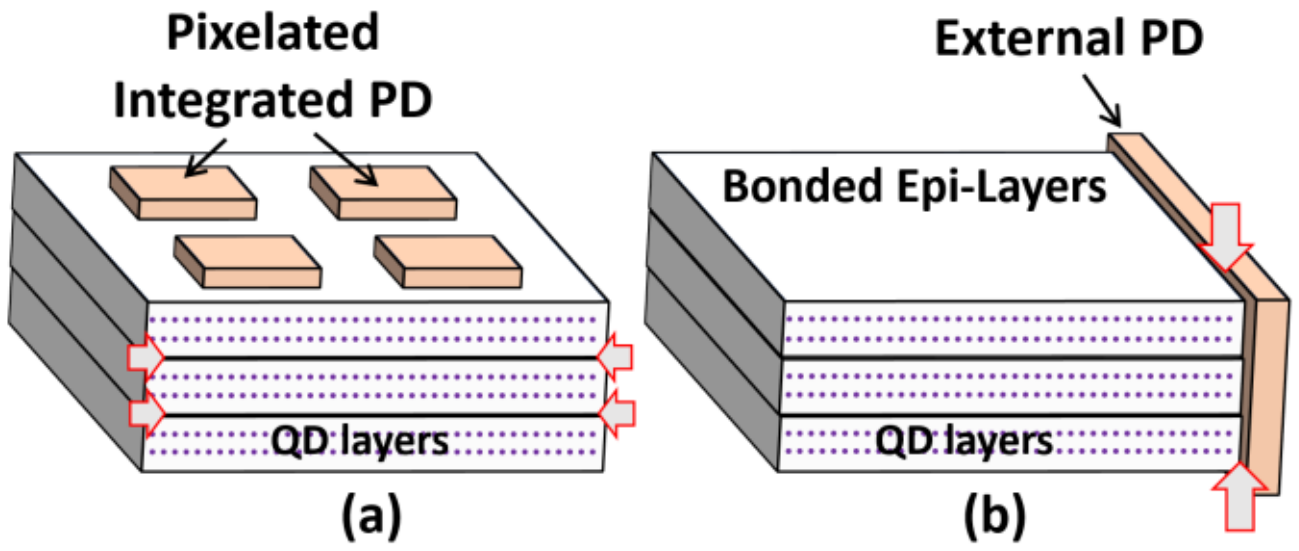

**Fig. 11.** (a) Pixelated detector design comprising bonded QD scintillation epitaxial layers with optically transparent interfaces. The integrated PD defines the pixel size. (b) Bonded QD epi-layer pixel coupled to an external photodiode positioned at the edge of the structure. Arrows indicate the critical optically transparent interfaces.

An alternative approach to increasing detector thickness is to bond two or more relatively thin QD scintillator layers together, as illustrated in Fig. 11. The key challenge is achieving a bonded interface with high optical transparency. Direct or fusion bonding is typically a method of choice for optically coupling III-V semiconductor components [41-43]. This approach requires flat bonding surfaces, with a roughness below 0.5 nm and thorough surface cleaning. The bonding process must also be conducted at a relatively low temperature, typically around 400 °C, to avoid decomposition of the III-V semiconductor materials.

A pixelated design (Fig. 11a) enables the measurement of both position and time. If films with a thickness of 100 microns can be successfully grown, full wafer processing similar to that used in silicon technology may become feasible. Alternatively, multiple ~25 µm thick QD scintillator layers could be stacked, provided that the bonded interfaces remain optically transparent over the entire range of incident angles. Another approach, illustrated in Fig. 11b, is to collect the luminescence signal using an external PD positioned at the edges of the stacked structure, with the entire sandwich acting as a single pixel.

In this configuration, the bonding interfaces between the QD epitaxial layers can be relatively thick and use a low-index bonding material, allowing each layer to function as an independent waveguide.

The main advantage is the potential to extend the detector length to several millimeters, orders of magnitude beyond the thickness of current devices. However, achieving low-loss optical guiding and efficient extraction of luminescence into the external PD remains a significant challenge. Both design approaches are technically demanding but offer the potential for excellent timing performance by increasing signal amplitude.

## *5.2. Increasing Detector Efficiency*

Another critical challenge is increasing the collected charge by improving the conversion efficiency of the QDSD, which currently does not exceed 15%. Several approaches can be envisioned to address this limitation.

First, the luminescence efficiency of QDs at room temperature typically does not exceed 40-50% (Fig. 12), compared to LN2-cooled operation. As noted above, lowering operation temperature should significantly improve electron localization within the QDs and reduce the loss of primary ionization electrons through non-radiative recombination in the barrier. Thus, cooling the detector is expected to improve both its conversion efficiency and radiation hardness.

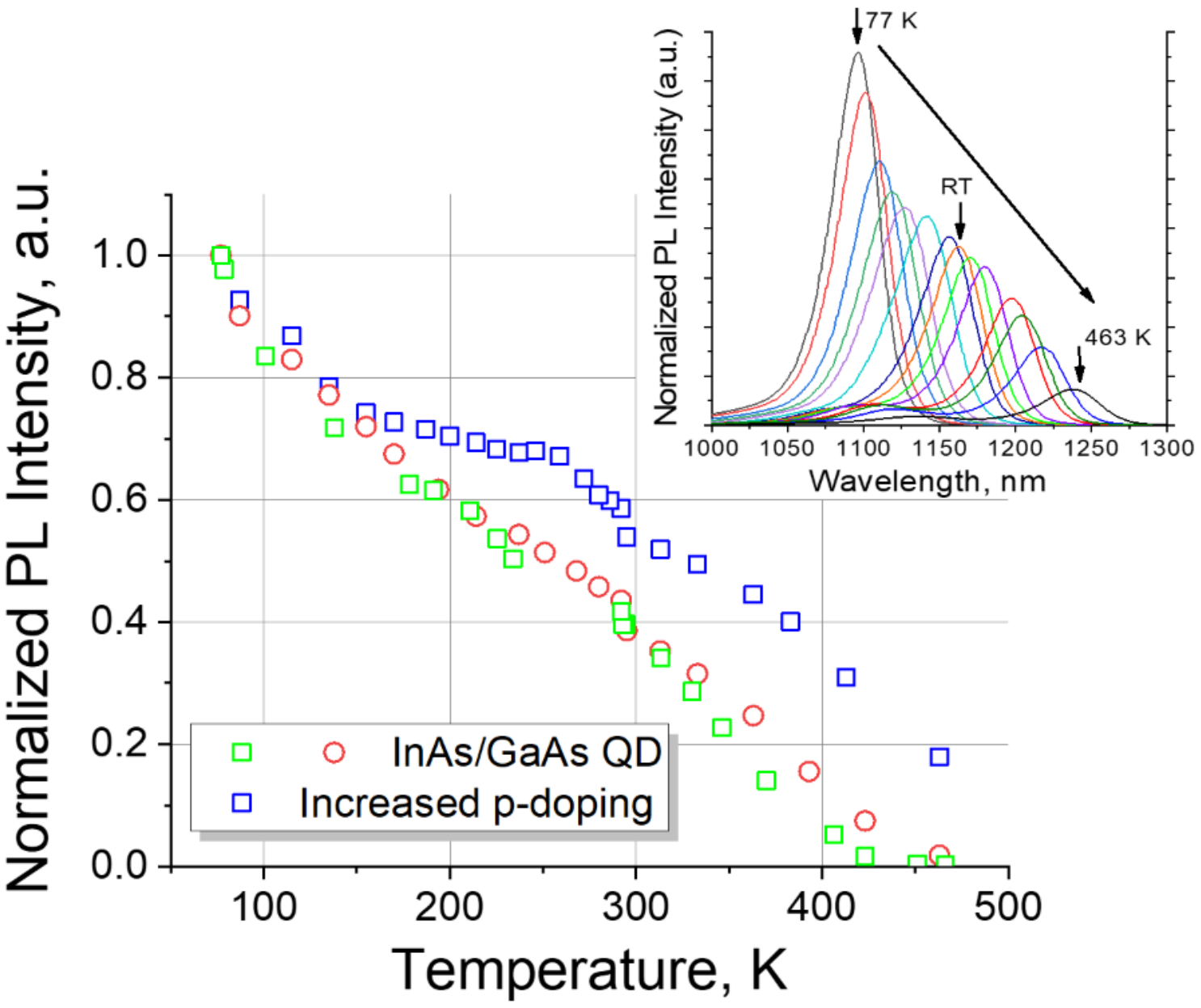

**Fig. 12.** (a) Temperature dependence of the integrated photoluminescence (PL) intensity of the QD structures with different QD layer designs. The Inset: PL spectra dependence of temperature in the QD structure with higher doping. Excitation intensity 50 $mW/cm^2$, laser wavelength 650 nm.

Second, the device design should be optimized to take full advantage of improved processing technology. This includes reducing optical scattering losses at the surfaces and minimizing light absorption by internal detector components, such as the back contact and the metamorphic PD layer. Another important consideration is reducing the series resistance of the ground contact, particularly at low temperatures, while avoiding additional optical losses. These are among several design and processing improvements that could further increase the overall conversion efficiency.

Third, the conversion efficiency can be increased by integrating a low-gain avalanche section into the PD, similar to the gain layer used in LGADs. Unlike in LGADs, the PD in the QDSD is only 1-4 µm thick and therefore should not introduce significant additional temporal broadening of the signal. However, monolithic integration of a metamorphic APD presents a significant challenge because the high defect density associated with metamorphic growth can result in high dark currents and instability under high electric fields. Consequently, a monolithic approach would likely limit the internal gain to approximately 3-10, corresponding to a 2–4 times improvement in the signal-to-noise ratio. It is more likely that the APD could be integrated using a heterogeneous approach, with bonding in either of the geometries shown in Fig. 10a or b. Naturally, addition of the gain section will affect the radiation hardness of the entire device.

## 6. Conclusions

The quantum dot scintillation detector utilizing an InAs/GaAs heterostructure with a monolithically integrated photodetector, offers a promising approach to ultrafast particle tracking. By combining rapid optical signal generation and collection with intrinsically suppressed Landau noise, it can overcome key limitations of conventional silicon LGADs. The key feature of the QDSD is that its timing performance can be enhanced by increasing the scintillator thickness and, consequently, the collected charge, without inducing significant signal broadening, higher detector capacitance, or increased electronic noise. For MIPs, the QDSDs are projected to outperform LGADs at thicknesses above approximately 40 µm. A time resolution of 10 ps or better may be achievable at thicknesses exceeding ~120 µm at near-unity detection efficiency, or 240 µm at 50% efficiency. Alpha-particle measurements have demonstrated timing jitter of approximately 10 ps for a collected charge of 10 fC and 4 ps at 30 fC.

The main technological challenges are the limited thickness of current epitaxial structures (20–30 µm) and the relatively low charge collection efficiency (~15%). Promising improvement strategies include growing thicker QD heterostructures, stacking multiple scintillator layers, reducing optical losses, and integrating an avalanche photodiode to increase the collected signal. Proton irradiation studies demonstrate that radiation tolerance can be substantially improved by replacing the GaAs barrier with a wider bandgap AlGaAs barrier, which enhances carrier localization and suppresses nonradiative recombination. Lowering the operating temperature offers an additional means to improving both conversion efficiency and radiation hardness. In InAs QD/AlGaAs structures, the equivalent 1MeV neutron radiation fluence required to reduce the luminescence efficiency by half increases from $5 \times 10^{15}$ $n_{eq}/cm^2$ at room temperature to $8 \times 10^{15}$ $n_{eq}/cm^2$ at liquid nitrogen temperature.

In conclusion, the QDSD offers a promising path toward 4D particle tracking with timing resolution at and below 10 ps. Achieving this performance will require advances in scintillator thickness, conversion efficiency, optical coupling, and radiation tolerance. These improvements could enable fast, low-mass tracking detectors for future high-luminosity particle physics experiments.

## CRediT authorship contribution statement

**T. Mahajan:** Writing - original draft, Investigation, Software. **G. Biswal:** Investigation, Software. **M. Yakimov**: Writing - original draft, Methodology, Conceptualization, Supervision. **V. Tokranov**: Methodology, Investigation. **M. Hedges**: Methodology, Validation, Writing - review and editing. **P. Murat:** Methodology, Data curation, Conceptualization. **L. Casias**: Methodology, Investigation. **S.J. Addamane**: Methodology, Writing - review and editing. **S. Oktyabrsky**: Writing - original draft, Methodology, Data curation, Conceptualization, Supervision.

## Declaration of generative AI and AI-assisted technologies in the manuscript preparation process

During the preparation of this work, the authors used Gemini in order to refine the grammar and to improve overall readability of the text. After using this tool, the authors reviewed and edited the content as needed and take full responsibility for the content of the published article.

## Declaration of competing interest

The authors declare that they have no known competing financial interests or personal relationships that could have appeared to influence the work reported in this paper.

## Acknowledgments

The authors would like to acknowledge support from the U.S. Department of Energy (DOE), Office of Science, under Award DE-SC0025402. This work was performed, in part, at the Center for Integrated Nanotechnologies, an Office of Science User Facility operated for the U.S. DOE Office of Science. Sandia National Laboratories is a multimission laboratory managed and operated by National Technology & Engineering Solutions of Sandia, LLC, a wholly owned subsidiary of Honeywell International, Inc., for the U.S. DOE’s National Nuclear Security Administration under contract DE-NA-0003525. The views expressed in the article do not necessarily represent the views of the U.S. DOE or the United States Government. L.C. and S.J.A. acknowledge funding from Sandia's LDRD Program.

### Data availability

The datasets generated and/or analyzed during the current study are available from the corresponding author upon reasonable request.